\documentclass[reprint,twocolumn,superscriptaddress,amsmath,longbibliography,amssymb,
showkeys,prl,nofootinbib]{revtex4-2}

\usepackage{graphicx}% Include figure files
\usepackage{dcolumn}% Align table columns on decimal point
\usepackage{bm}% bold math
\usepackage{multirow}
\usepackage{array}
\usepackage{amsmath}

\usepackage[usenames,dvipsnames]{xcolor}
\definecolor{nblue}{rgb}{0.0, 0.0, 1.0}
\definecolor{magenta}{rgb}{0.79, 0.08, 0.48}
\usepackage[colorlinks,linkcolor=nblue,urlcolor=magenta,citecolor=magenta,plainpages=false,pdfpagelabels,breaklinks]{hyperref}

\newcommand{\beq}{\begin{equation}}
\newcommand{\eeq}{\end{equation}}
\newcommand{\bea}{\begin{eqnarray}}
\newcommand{\eea}{\end{eqnarray}}

\begin{document}

\title{Structural, magnetic, and transport properties of Co/Cr/V co-intercalated single-crystal NbS$_2$}

\author{Alltrin Dhana Raja Gopal}
\affiliation{Zhejiang Provincial Key Laboratory of Quantum Precision Measurement, School of Physics and Optical Engineering, Zhejiang University of Technology, Hangzhou 310023, China}

\author{Mukesh Suthar}
\affiliation{Institute of Physics, Academia Sinica, Taipei 10617, Taiwan}

\author{Chen-En Yin}
\affiliation{Department of Physics, National Tsing Hua University, Hsinchu 30013, Taiwan}

\author{Fangjian Zhao}
\affiliation{Zhejiang Provincial Key Laboratory of Quantum Precision Measurement, School of Physics and Optical Engineering, Zhejiang University of Technology, Hangzhou 310023, China}

\author{Shouli Zhou}
\affiliation{College of Information Engineering, Zhejiang University of Technology, Hangzhou 310023, China}

\author{Yalei Huang}
\affiliation{Zhejiang Provincial Key Laboratory of Quantum Precision Measurement, School of Physics and Optical Engineering, Zhejiang University of Technology, Hangzhou 310023, China}
\affiliation{ZJUT Yinhu Research Institute of Innovation and Entrepreneurship, Fuyang District, Hangzhou 311400, China}

\author{Chunqiang Xu}
\affiliation{School of Physical Science and Technology, Ningbo University, Ningbo 315211, China}

\author{Xiangzhuo Xing}
\affiliation{Key Laboratory of Quantum Materials under Extreme Conditions in Shandong Province,
School of Physics and Physical Engineering, Qufu Normal University, Qufu 273165, China}

\author{Horng-Tay Jeng}
\email[]{jeng@phys.nthu.edu.tw}
\affiliation{Department of Physics, National Tsing Hua University, Hsinchu 30013, Taiwan}
\affiliation{Institute of Physics, Academia Sinica, Taipei 10617, Taiwan}
\affiliation{Physics Division, National Center for Theoretical Sciences, Taipei 10617, Taiwan}

\author{Raman Sankar}
\email[]{sankarndf@gmail.com}
\affiliation{Institute of Physics, Academia Sinica, Taipei 10617, Taiwan}

\author{Xiaofeng Xu}
\email[]{xuxiaofeng@zjut.edu.cn}
\affiliation{Zhejiang Provincial Key Laboratory of Quantum Precision Measurement, School of Physics and Optical Engineering, Zhejiang University of Technology, Hangzhou 310023, China}
\affiliation{ZJUT Yinhu Research Institute of Innovation and Entrepreneurship, Fuyang District, Hangzhou 311400, China}

\date{\today}

\begin{abstract}
We present a comprehensive investigation of the structural, magnetic and transport properties of Co/Cr/V co-intercalated transition metal dichalcogenide  Nb$\mathrm{S}_{2}$ single crystal, namely $\mathrm{Co}_{0.4}\mathrm{Cr}_{0.4}\mathrm{V}_{0.2}\mathrm{Nb}_{3}\mathrm{S}_{6}$, which undergoes a spin-glass transition at a freezing temperature $T_f$$\sim$31 K. The temperature-dependent magnetization $M$($T$) curves exhibit a clear bifurcation between the zero-field-cooled and field-cooled branches, and the AC susceptibility reveals a pronounced frequency-dependent shift of the characteristic peak anomaly, both of which confirm the presence of a spin-glassy phase below $T_f$. The electrical resistivity displays metallic behavior down to low temperatures, followed by an upturn that can be well described by the Kondo scattering scaling theory. The observed negative magnetoresistance obeys the semiclassical Khosla-Fischer scaling law, indicating the existence of local magnetic moments and the high-order $s$-$d$ exchange interaction in our system. Hall measurements further identify a small anomalous Hall component that can be ascribed to the extrinsic side jump mechanism. Additionally, specific heat exhibits a small anomaly at $T_f$, providing clear thermodynamic evidence for this spin-glass transition. Collectively, these results demonstrate the coexistence of spin-glass freezing, Kondo physics, and anomalous electrical transport in this single-crystal system, offering valuable insights into the interplay between disorder, magnetism, and anomalous transport phenomena in magnetically intercalated transition metal dichalcogenides.

\end{abstract}

%\keywords{metamagnetism, antiferromagnet, altermagnet, heavy fermions}
\maketitle

\section{Introduction}

A spin glass refers to a mixed-interacting magnetic system that is characterized by a random, yet cooperative freezing of spins at a crossover temperature $T_f$ (the freezing temperature) below which a highly irreversible, metastable frozen state emerges without long-range magnetic ordering \cite{binder1986spin,li2019spin}.
In spin glasses, spins are frozen in a spatially random manner without any long-range periodicity\cite{stein2013spin}. These systems exhibit extremely broad relaxation and equilibration time scales, as spins relax and re-equilibrate logarithmically slowly toward thermal equilibrium \cite{stein2013spin}. Disordered spin-glassy magnetic materials are promising platforms for quantum computing research, due to their intrinsic slow spin dynamics and robust many-body metastable states that facilitate the design of high-fidelity, resilient qubits. These exotic non-equilibrium magnetic properties have attracted widespread research interest for next-generation quantum computation \cite{katzgraber2015seeking}.

Transition metal dichalcogenides (TMDs) constitute a family of two-dimensional van der Waals (vdW) layered materials, where each transition metal cation is coordinated by six nearest chalcogen anions to form a perfect trigonal prismatic cage with $\mathrm{D}_{3h}$ symmetry \cite{leroux2018traces}. In $\mathrm{NbS}_{2}$, for example, these trigonal prismatic cages constitute a two-dimensional S-Nb-S slab, consisting of one hexagonal plane of Nb atoms sandwiched between two parallel hexagonal S atomic planes. The adjacent S-Nb-S slabs are weakly connected by van der Waals forces along the out-of-plane $c$ axis, thereby facilitating the mechanical exfoliation into atomically thin layers. Owing to this weakly bound vdW layered structure, other species can be readily intercalated into the vdW gaps of TMD frameworks. Thanks to these structural advantages, a vast variety of magnetic intercalants can be integrated, making this material family a versatile platform for tuning the intrinsic magnetic behaviors and probing the intimate interplay between chemical stoichiometry, crystal structure, and emergent magnetic phenomena, such as ferromagnetic, antiferromagnetic, and even altermagnetic ordering \cite{jungwirth2026symmetry,Dy2Sb5}.

Tailoring the type and stoichiometry of intercalants provides an effective strategy to modulate the electronic and magnetic properties of layered TMDs. Specifically, $\mathrm{NbS}_{2}$ intercalated with various transition metals (TM = V, Cr, Mn, Fe, Co, Ni) yields a series of intriguing functional materials, whose magnetic and electronic behaviors are highly dependent on the intercalant species and TM stoichiometry. For Fe-intercalated $\mathrm{NbS}_{2}$ ($\mathrm{Fe}_x$$\mathrm{NbS}_{2}$ with $x$ = 0.199, 0.239, 0.25, 0.33), antiferromagnetic ordering emerges with N\'{e}el temperature $T_N$ of 39 K, 151 K, 147 K, and 47 K, respectively \cite{friend1977electrical, tsuji2001thermodynamic, gorochov1981transport, doi1991spin, koyano2000magnetic}. Similarly, $\mathrm{V}_{1/3}$$\mathrm{NbS}_{2}$ undergoes an antiferromagnetic transition at approximately 50 K \cite{hall2021magnetic}. In contrast, $\mathrm{Cr}_{1/3}$$\mathrm{NbS}_{2}$ and $\mathrm{Mn}_{1/3}$$\mathrm{NbS}_{2}$ exhibit chiral helimagnetic behavior, while $\mathrm{Ni}_{1/3}$$\mathrm{NbS}_{2}$ displays an antiferromagnetic transition near 44 K \cite{zhang2021chiral, miyadai1983magnetic, hulliger1970magnetic, ghimire2013magnetic, dai2019critical, feng2022synthesis}. $\mathrm{Co}_{1/3}$$\mathrm{NbS}_{2}$ stabilizes collinear antiferromagnetic ordering below $\sim$26 K, as verified by neutron diffraction measurements, and hosts a prominent anomalous Hall effect (AHE) that occurs only below its N\'{e}el temperature \cite{friend1977electrical, feng2022synthesis, ghimire2018large, chen2025strain,khanh2025gapped}. Most recently, Dale \textit{et al.} reported the emergence of $g$-wave altermagnetic spin splitting in $\mathrm{CoNb}_{4}\mathrm{Se}_{8}$ \cite{dale2024relativistic}.

In this work, we present a detailed investigation on the Co/Cr/V co-intercalated $\mathrm{NbS}_{2}$ single crystals with the stoichiometry $\mathrm{Co}_{0.4}\mathrm{Cr}_{0.4}\mathrm{V}_{0.2}\mathrm{Nb}_{3}\mathrm{S}_{6}$. A spin glass transition is observed at $T_f$ $\sim$31 K. Below $T_f$, a negative magnetoresistance is detected, which can be quantitatively reproduced by the Khosla-Fischer model. At lowest temperatures, a resistivity upturn is observed that follows the Kondo scaling law. Furthermore, a weak yet discernible anomalous Hall effect is uncovered, whose origin falls within the side-jump scattering regime. A distinct specific-heat anomaly is also identified at $T_f$. Collectively, these results establish $\mathrm{Co}_{0.4}\mathrm{Cr}_{0.4}\mathrm{V}_{0.2}\mathrm{Nb}_{3}\mathrm{S}_{6}$ as an exceptional system for exploring intrinsic spin glass physics.

\begin{figure*}
\begin{center}
\includegraphics[width=0.98\textwidth]{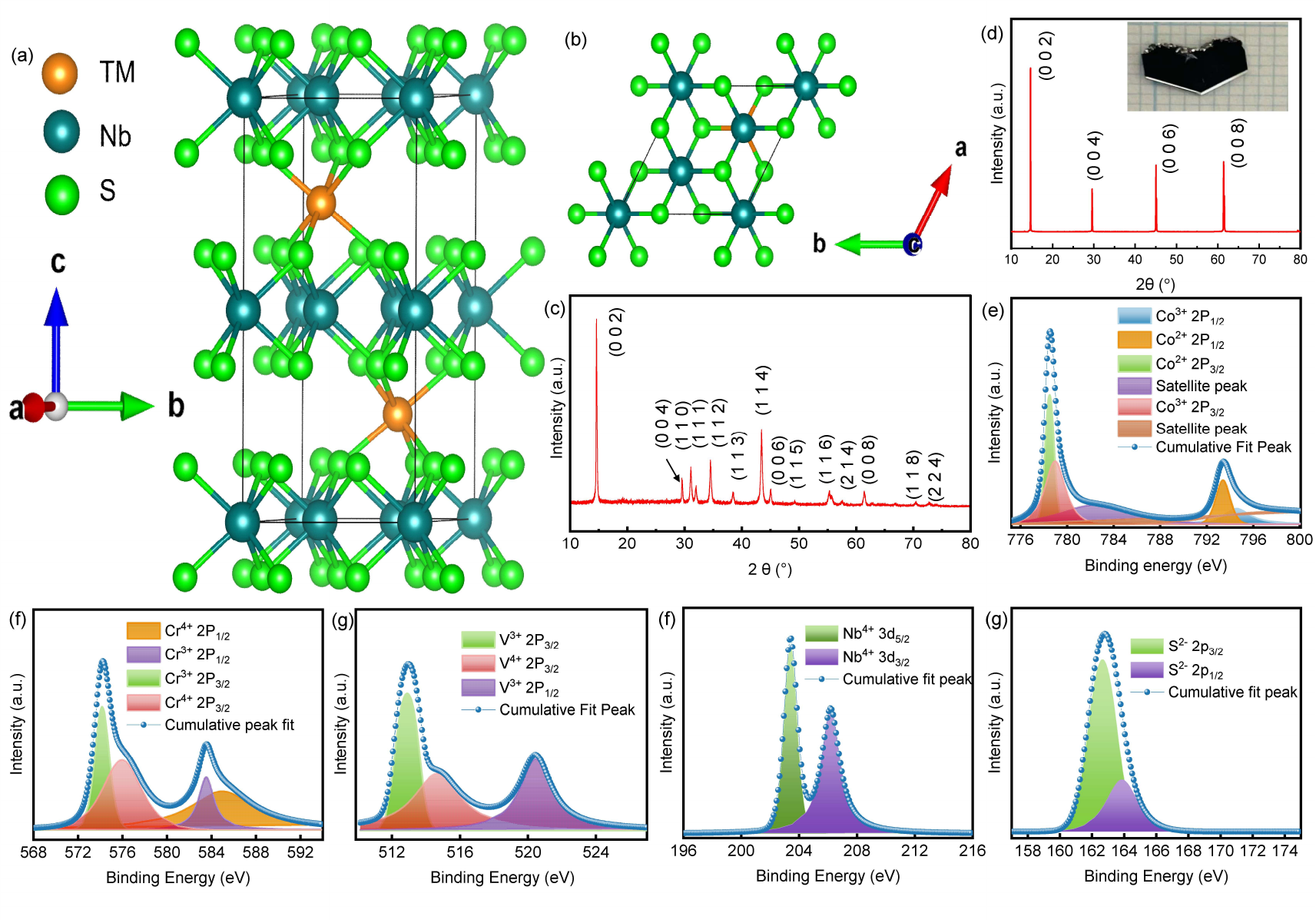}
\caption{\label{fig1} Crystal structure and sample characterizations of Co$_{0.4}$Cr$_{0.4}$V$_{0.2}$Nb$_3$S$_6$. (a,b) Crystal structures of TMNb$_3$S$_6$ (TM = Co, Cr, V). (c) Powder X-ray diffraction pattern of polycrystalline Co$_{0.4}$Cr$_{0.4}$V$_{0.2}$Nb$_3$S$_6$. (d) X-ray diffraction of a single crystal of Co$_{0.4}$Cr$_{0.4}$V$_{0.2}$Nb$_3$S$_6$, with the inset showing an optical photograph of the as-grown single crystals. (e-g) XPS spectra of Co, Cr, V, Nb, and S, respectively.}
\end{center}
\end{figure*}

\section{Methods}

Single crystals of $\mathrm{Co}_{0.4}\mathrm{Cr}_{0.4}\mathrm{V}_{0.2}\mathrm{Nb}_{3}\mathrm{S}_{6}$ were grown by chemical vapor transport (CVT) method using $\mathrm{I}_{2}$ as the vapor transport agent. Initially, the precursor powder materials were mixed with a stoichiometric amount of 5-6 N pure elements in the molar ratio of Co : Cr  : V: Nb : S = 0.4 : 0.4 : 0.2 : 3 : 6. The mixed precursors were placed into a quartz ampoule, which was then evacuated and sealed and
gradually heated up to 550 $^{\circ}$C, and subsequently maintained at 900 $^{\circ}$C for 7 days. Then, the pre-heated $\mathrm{Co}_{0.4}\mathrm{Cr}_{0.4}\mathrm{V}_{0.2}\mathrm{Nb}_{3}\mathrm{S}_{6}$ powder along with the transport $\mathrm{I}_{2}$ agent was loaded at one end of the specially designed silica ampoule, which was 43 cm long with an inner diameter of $\sim2.0$ cm and an outer diameter of 2.2 cm, for the CVT crystal growth. The loaded ampoule was then evacuated and flame-sealed before being placed into a two-zone tube furnace. The pre-reacted material, in combination with $\mathrm{I}_{2}$, was held at 900 $^{\circ}$C and the growth end was maintained at 800 $^{\circ}$C for 10 days. Finally, high-quality $\mathrm{Co}_{0.4}\mathrm{Cr}_{0.4}\mathrm{V}_{0.2}\mathrm{Nb}_{3}\mathrm{S}_{6}$ single crystals were harvested.

Powder X-ray diffraction was performed on a Bruker D8 diffractometer ($\lambda$= 1.54056 \AA{}) to identify the orientation of the as-grown $\mathrm{Co}_{0.4}\mathrm{Cr}_{0.4}\mathrm{V}_{0.2}\mathrm{Nb}_{3}\mathrm{S}_{6}$ single crystals. The elemental compositions of the synthesized single crystals were determined by electron probe microanalysis (EPMA). The chemical states were analyzed by using X-ray Photo-electron Spectroscopy (XPS, Thermo Scientific Inc. K-Alpha) equipped with a microfocus monochromatic Al K$\alpha$ X-ray having a spot diameter of 400 $\mu$m. The obtained data were calibrated by the binding energy of the C 1$s$ line at $\sim$284.8 eV.  Magnetization measurements were carried out using a superconducting quantum interference device (SQUID)-vibrating sample magnetometer (VSM) (Quantum Design, USA). Heat capacity and resistivity measurements were performed on the physical property measurement system (PPMS) (Quantum Design, USA).

\section{Results}

\begin{figure*}
\begin{center}
\includegraphics[width=0.95\textwidth]{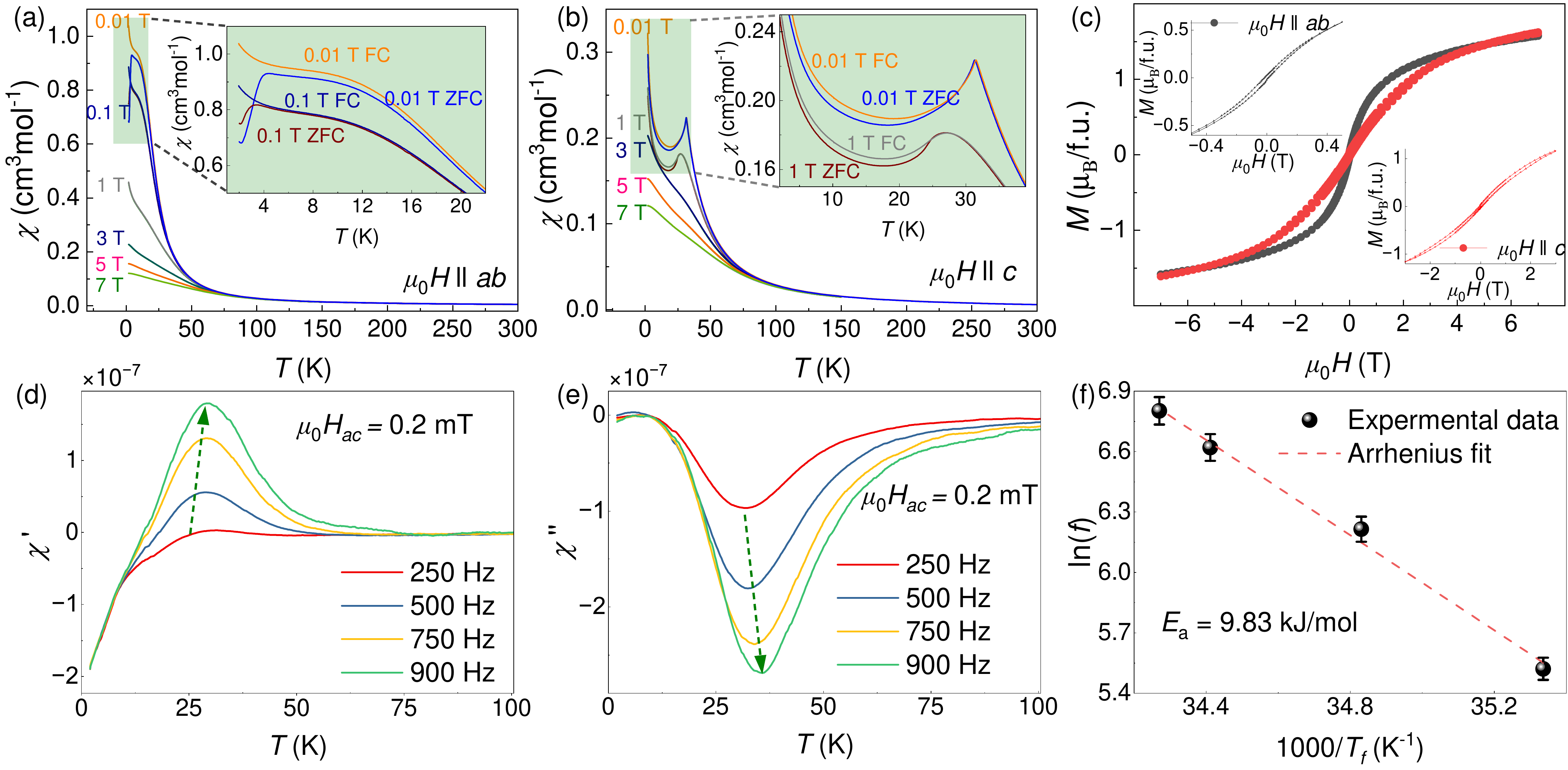}
\caption{\label{fig2} DC and AC susceptibility. (a) DC susceptibility versus temperature for field applied parallel to the $ab$-plane, $H \parallel ab$. Inset: ZFC/FC bifurcation. (b) DC magnetic susceptibility versus temperature for field applied parallel to the $c$-axis, $H \parallel c$. Inset: divergence of ZFC and FC susceptibilities at low temperatures. (c) Isothermal magnetization hysteresis loops measured at 2~K for $H \parallel c$ (red, closing at $\pm 2$~T) and for $H \parallel ab$ (black, closing at $\pm 0.4$~T). Inset: expanded low-field region showing finite coercivity for both directions. (d) Real part of the AC susceptibility, $\chi'$, as a function of temperature at various frequencies. (e) Imaginary part, $\chi''$, as a function of temperature at the same frequencies. (f) Arrhenius plot of $\ln(f)$ versus inverse freezing temperature 1000/$T_f$, where $T_f$ is obtained from the peak in $\chi'$. The solid line is the Arrhenius fit that yields the activation energy $E_{\mathrm{a}}$.}
\end{center}
\end{figure*}

The crystal structure of the TMNb$_{3}$S$_{6}$ (TM=Co, Cr, V) is shown in Figure~\ref{fig1} ((a) and (b)). To verify the phase purity of the doped derivative, we collected a powder X-ray diffraction pattern and compared it directly with that of the parent compound. As shown in Figure~\ref{fig1}(c) the diffraction pattern of $\mathrm{Co}_{0.4}\mathrm{Cr}_{0.4}\mathrm{V}_{0.2}\mathrm{Nb}_{3}\mathrm{S}_{6}$ exhibits exactly the same set of Bragg reflections as the parent phase, with no additional peaks. In Figure~\ref{fig1}(d), X-ray diffraction (XRD) patterns display sharp (00l) diffraction peaks of the single crystal, aligning with a hexagonal structure with the $c$-axis parameter of $c$=11.83 \AA{} (space group P6$_{3}$22, No. 182). Figures~\ref{fig1}(e-g) present the XPS spectra of Co, Cr, V, Nb and S elements respectively, revealing the mixed valance states for all transition metal constituents. Specifically, Co exists as Co$^{3+}$ and Co$^{2+}$, Cr as Cr$^{4+}$, Cr$^{3+}$ and V as V$^{4+}$, V$^{3+}$, with the spin-orbit splitting ($\Delta$E$_1$) energy value of 14.89 eV, 9.30 eV, 7.45 eV respectively. The XPS spectra for niobium (Nb$^{4+}$) and sulfur (S$^{2-}$) exhibit well-resolved spin-orbit doublets originating from the 3$d$ and 2$p$ core electronic levels, with spin-orbit separation energy of 2.80 eV and 1.21 eV respectively. All these spectral parameters are consistent with previously reported literature values \cite{ivanova2007x, manning2007spectroscopic, jiang2025zero,sun2020optical}. The stoichiometric composition of the as-grown single crystals was further confirmed by combined EMPA and ICP-MS measurements. Furthermore, as seen from the supplementary Fig. S1, the energy dispersive x-ray (EDX) mapping clearly demonstrates the uniform distribution of Co, Cr, V, Nb and S elements in our specimens.

To elucidate the intrinsic magnetic properties of $\mathrm{Co}_{0.4}\mathrm{Cr}_{0.4}\mathrm{V}_{0.2}\mathrm{Nb}_{3}\mathrm{S}_{6}$ single crystals, temperature-dependent magnetization measurements were carried out in both zero-field-cooled (ZFC) and field-cooled (FC) modes, with the external magnetic fields applied parallel to the crystallographic $ab$-plane and $c$-axis. Figures~\ref{fig2}(a) and \ref{fig2}(b) show the DC magnetic susceptibility $\chi$($T$) measured with the field ($H$ = 0.01 T, 0.1 T, 1 T, 3 T, 5 T, 7 T) parallel to the $ab$-plane and the $c$-axis, respectively. A prominent magnetic transition at $T_f$ $\sim$31.5 K, under $H$=0.1 T, is observed when $H \parallel c$, while the feature for $H \parallel ab$ is much weaker and occurs only below 4 K. This suggests the $c$-axis is the easy axis for the magnetic moment alignment. When $H$=1 T, $T_f$ is suppressed to $\sim$27 K for $H \parallel c$. As field increases, this $T_f$ vanishes completely. Supplementary Fig. S4 shows the magnetic phase diagram constructed from the temperature-dependent magnetization $\chi(T)$ measured in fields applied parallel to the crystallographic $c$ axis, $\mu_0 H \parallel c$. The insets of Fig.~\ref{fig2}(a) and~\ref{fig2}(b) both show a clear divergence between ZFC and FC curves below $T_f$ for both field orientations, characteristic of a spin glass state \cite{blundell2001magnetism}. Isothermal magnetization loops at 2 K for both field orientations in Fig.~\ref{fig2}(c) reveal the small hysteresis: for $H \parallel c$, the loop is closed at $\pm 2$~T, whereas for $H \parallel ab$, loop closes already at $\pm 0.4$~T.

To further confirm the spin glass nature, the dynamic AC susceptibility is shown in Figs.~\ref{fig2} (d) and~\ref{fig2} (e). The real part $\chi'$ (Fig. 2(d)) of the AC susceptibility exhibits a well-defined peak that grows in intensity and shifts upward in temperature. Meanwhile, the imaginary part $\chi''$ (Fig. 2(e)) displays a valley-shaped minimum that deepens and shifts to higher temperatures with increasing frequency. These features are the hallmarks of spin glass formation in this compound. Further using the Mydosh parameter, defined as $C$ = $\frac{\Delta T_f}{T_f \log_{10} \Delta f}$~\cite{Kroder,Gangwar}, we obtain $C$= 0.04. This value falls within the typical range for canonical spin glasses, whose $C$ generally lies between 0.005 and 0.08~\cite{Kroder,Gangwar}. In addition, our result lies outside the range anticipated for superparamagnets and cluster glasses (\(C = 0.1\)-\(0.28\)). The frequency-dependent peak temperature $T_f$ in $\chi'$ was used to construct the Arrhenius plot in Fig.~\ref{fig2}(f), i.e., $\ln f = \ln f_{0} - \frac{E_{a}}{RT_{f}}$, where $R$ is the gas constant \cite{zheng2021vitrimers}. From the Arrhenius plot of $\ln f$ versus $1000/T_f$ (K$^{-1}$), the linear relation yields the activation energy $E_a$$\approx$ 9.83~kJ/mol. Supplementary Fig. S2 provides further details on relaxation time, by the fitting to the Vogel-Fulcher law, \(\tau = \tau_0 \exp\left( \frac{E_a}{k_B (T_f - T_0)} \right)\)and the power-law model, \(\tau = \tau_0 \left( \frac{T_f}{T_{SG}} - 1 \right)^{-z v}\)~\cite{Kroder,Gangwar}. The Vogel-Fulcher law fitting gives \(\tau_0\) = \(3.98 \times 10^{-5}\,\mathrm{s}\), \(T_0 = 26.5\,\mathrm{K}\) and \(\frac{E_a}{k_B} = 9.67\,\mathrm{K}\) while the power-law model yields \(\tau_0\) = \(6.6 \times 10^{-6}\,\mathrm{s}\), \(T_{SG} = 27.5\,\mathrm{K}\), \(zv \)= 1.99.

\begin{figure*}
\begin{center}
\includegraphics[width=0.98\textwidth]{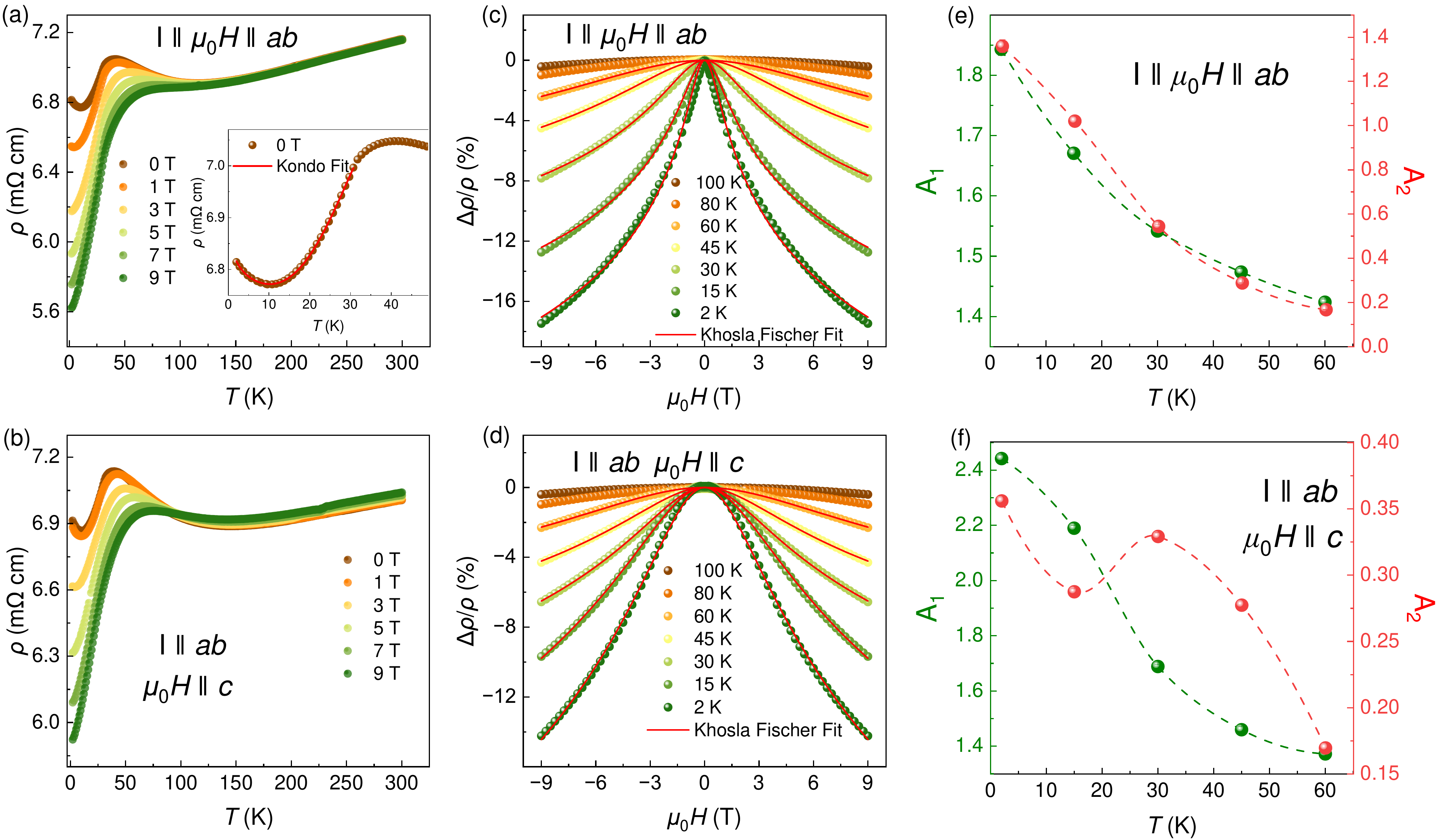}
\caption{\label{fig3} Electrical transport. (a) Temperature dependence of resistivity measured with the electrical current and magnetic field both parallel to the $ab$-plane ($I \parallel ab$, $H \parallel ab$) in fixed fields. Inset shows the zero-field curve fitted by the Kondo model (red solid line). (b) Resistivity for $I \parallel ab$ and field parallel to the $c$-axis ($H \parallel c$) under the same fields. Note that the zero-field resistivities shown in panels (a) and (b) differ slightly, as they were measured with different electrical contacts. (c) $\Delta\rho/\rho$ as a function of field for $H \parallel ab$ at selected temperatures. Red solid lines are fits to the Khosla--Fischer expression $\Delta\rho/\rho=-A_1^2\ln(1+A_2^2H^2)$. (d) Corresponding MR data and Khosla--Fischer fits for $H \parallel c$. (e) Temperature evolution of the fitting parameters $A_1$ and $A_2$ for $H \parallel ab$. Note the anomaly in the slope near $T_{\mathrm{f}}$. (f) Parameters $A_1$ and $A_2$ for $H \parallel c$. Note the more pronounced slope change near $T_{\mathrm{f}}$ in this field direction.}
\end{center}
\end{figure*}

\begin{figure}
\begin{center}
\includegraphics[width=\columnwidth]{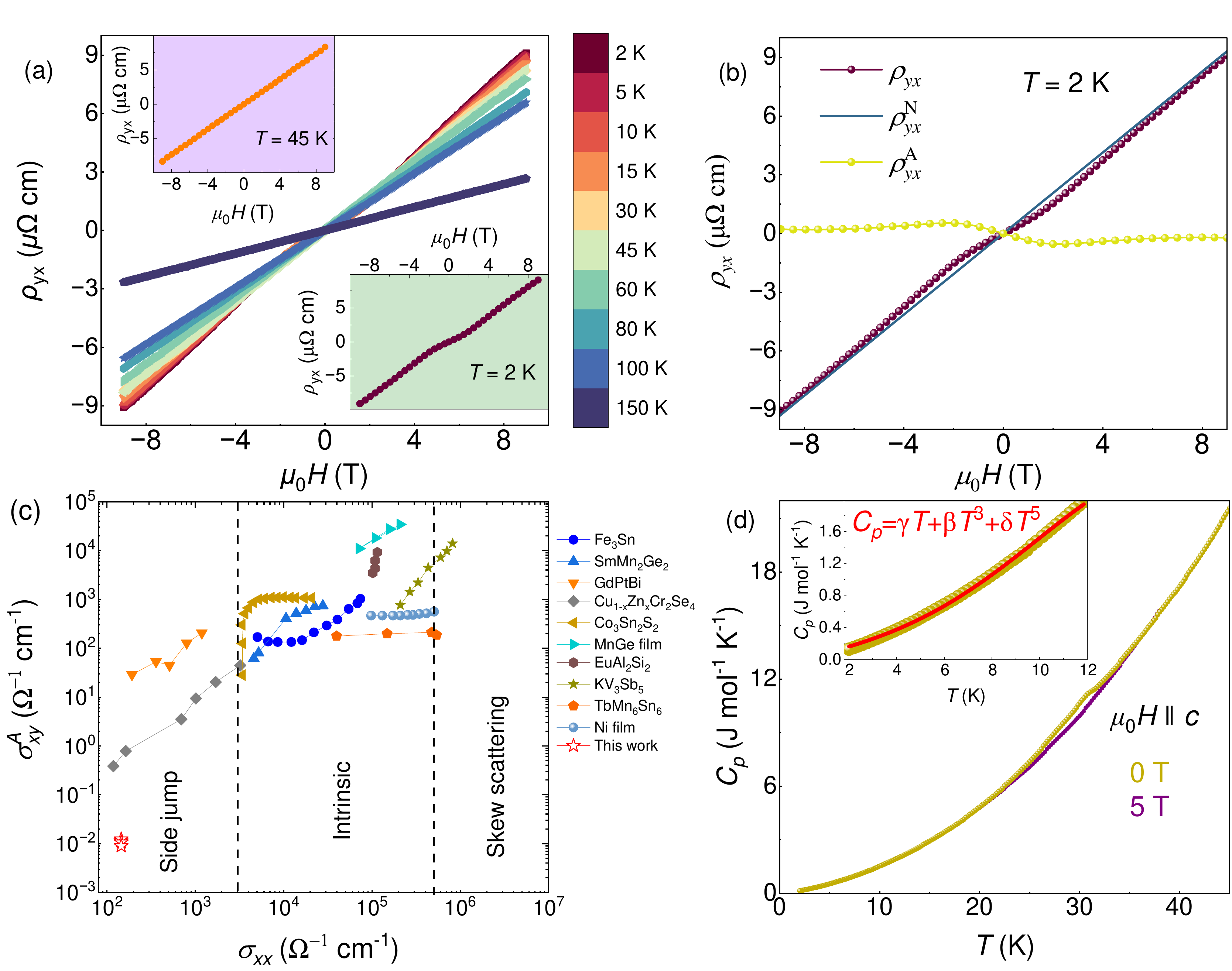}
\caption{\label{fig4} Anomalous Hall effect and specific heat. (a) Hall resistivity $\rho_{yx}$ as a function of magnetic field at temperatures from 2~K to 150~K. The insets show the 2~K and 45~K data. (b) Decomposition of the total Hall resistivity at 2~K into the ordinary part $\rho_{yx}^{N}$ and the anomalous contribution $\rho_{yx}^{A}$. (c) Anomalous Hall conductivity $\sigma_{xy}^{A}$ versus longitudinal conductivity $\sigma_{xx}$ for the present compound (this work) and previously published materials\cite{low2023effect,singh2024tuning,suzuki2016large, miyasato2007crossover,liu2018giant,fujishiro2021giant,chen2024colossal, yang2020giant,yin2020quantum}. The data lie in the side-jump regime and show the lowest side-jump value among the compared systems. (d) Temperature dependence of the specific heat $C_{p}$ at 0~T and 5~T. The inset demonstrates the low-temperature specific heat in zero field fitted with $C_{p}=\gamma T+\beta T^{3}+\delta T^{5}$.}
\end{center}
\end{figure}

We further performed the temperature-dependent resistivity measurements to characterize the electrical transport properties of $\mathrm{Co}_{0.4}\mathrm{Cr}_{0.4}\mathrm{V}_{0.2}\mathrm{Nb}_{3}\mathrm{S}_{6}$. The temperature-dependent resistivity curves measured at fixed magnetic fields are shown in Fig.~\ref{fig3}(a) (I $\parallel$ $ab$, $H$ $\parallel$ $ab$) and Fig.~\ref{fig3}(b) (I $\parallel$ $ab$, $H$ $\parallel$ $c$). The zero-field curves exhibit a low-temperature upturn that can be well described by a Kondo model \cite{hien2021electrical}  with the standard expression of

\begin{equation}
\begin{aligned}
\rho(T)=\rho_{\mathrm{sat}}\frac{\rho_0+AT^n}{\rho_0+AT^n+\rho_{\mathrm{sat}}}-\rho_k\ln T.
\end{aligned}
\label{eq:one}
\end{equation}

%\[
%\rho(T)=
%\rho_{\mathrm{sat}}
%\frac{\rho_0+AT^n}
%{\rho_0+AT^n+\rho_{\mathrm{sat}}}
%-\rho_k\ln T
%\]
\noindent where $\rho_{\mathrm{sat}}$, $\rho_0$, $A$, and $n$ are constants, and $\rho_k$ represents the contribution from the Kondo effect. The fitting to the zero-field data yields $\rho_{\mathrm{sat}}$ = 7.65~m$\Omega$~cm, $\rho_0$ = 74.24~m$\Omega$~cm, $A$ = 4.22, $n$ = 3.4, and $\rho_k$ = 0.035~m$\Omega$~cm as shown in the inset of Fig.~\ref{fig3}(a). Applied magnetic fields effectively suppress this low-temperature resistivity upturn, giving rise to negative magnetoresistance (MR). The negative MR is plotted in Fig.~\ref{fig3}(c) and~\ref{fig3}(d) for the two field directions, together with the fits to the semi-empirical Khosla-Fischer expression \cite{hien2021electrical, barzola2012quantum, khosla1970magnetoresistance}

\begin{equation}
\begin{aligned}
\frac{\Delta \rho}{\rho}=-A_1^2 \ln\left(1+A_2^2H^2\right).
\end{aligned}
\label{eq:two}
\end{equation}

% \[
%\frac{\Delta \rho}{\rho}
%=
%-A_1^2 \ln\left(1+A_2^2H^2\right)
%\]

\noindent This Khosla-Fischer negative MR is inferred from the calculation of the third order of $s$-$d$ exchange Hamiltonian. The validity of the semiempirical Khosla-Fischer model in $\mathrm{Co}_{0.4}\mathrm{Cr}_{0.4}\mathrm{V}_{0.2}\mathrm{Nb}_{3}\mathrm{S}_{6}$ suggests the existence of local magnetic moments and the high-order $s$-$d$ exchange interaction in our system~\cite{zapata2019s}. The temperature dependence of the fitting parameters $A_1$ and $A_2$ is summarized in Fig.~\ref{fig3}(e) for $H \parallel ab$ and in Fig.~\ref{fig3}(f) for $H \parallel c$. A clear slope-change anomaly is seen near $T_{\mathrm{f}}$ for $H \parallel c$ and is less pronounced for $H \parallel ab$; this is consistent with the more pronounced change at $T_{\mathrm{f}}$ in $\chi(T)$ for $H \parallel c$ in Fig.~\ref{fig2}.

The Hall resistivity $\rho_{yx}$ measured from 2 K to 150 K is displayed in Fig. 4(a) where subtle nonlinear behavior emerges at low temperatures, a characteristic signature of the anomalous Hall effect (AHE). Figure 4(b) explicitly separates the total $\rho_{yx}$ at 2~K into the ordinary part $\rho_{xy}^{N}$
and the anomalous contribution $\rho_{xy}^{A}$. The anomalous Hall conductivity $\sigma_{xy}^{A}$ (calculated from the standard tensor relation
$\sigma_{xy}=-\frac{\rho_{xy}}{\rho_{xx}\rho_{yy}+\rho_{yx}^{2}}$) \cite{gourgout2022magnetic}
is plotted against the longitudinal conductivity $\sigma_{xx}$ in Fig.~\ref{fig4}(c) along with literature data from other known systems. The present compound lies on the scaling line characteristic of the side-jump mechanism. Remarkably, its $\sigma_{xy}^{A}$ value is the smallest among all reference systems, placing this material at the lower boundary of the side-jump regime. In order to further confirm the side-jump mechanism, we performed the Tian-Ye-Jin (TJY) scaling model~\cite{Tian}, \(\rho_{AH} = A \rho_{xx} + B \rho_{xx}^{2}\), where the first term \(A \rho_{xx}\) arises from the skew scattering and the second term \(B \rho_{xx}^{2}\) involves both the intrinsic Berry curvature and the side jump scattering contributions. TJY scaling model was performed at two different temperatures 2 K and 15 K, as shown in the supplementary Fig S3. It is found that the linear coefficient $A$ from the skew scattering is nearly zero and the quadratic $B$ coefficient due to the intrinsic Berry curvature or the side jump scattering dominates for 2 K and 15 K. Collectively, these analyses suggest that the side jump scattering is the dominant mechanism for the anomalous Hall effect in this system.

Temperature-dependent specific heat $C_{p}$ measured at 0 T and 5 T is presented in Fig.~\ref{fig4}(d). A distinct thermodynamic anomaly emerges at $T_{f}$ in the zero-field curve, which is suppressed in 5 T. The low-temperature specific heat in zero field (Fig.~\ref{fig4}(d) inset) is well described by $C_p = \gamma T + \beta T^3 + \delta T^5$. The extracted linear electronic coefficient is $\gamma \approx 77.65$~mJ~mol$^{-1}$~K$^{-2}$. This coefficient is drastically enhanced compared with conventional metals, indicative of moderately heavy quasiparticle effective masses in this system \cite{gauzzi2019fermi}.

\section{Discussions and Conclusion}

All experimental data reported herein construct a unified physical picture for the single-crystal $\mathrm{Co}_{0.4}\mathrm{Cr}_{0.4}\mathrm{V}_{0.2}\mathrm{Nb}_{3}\mathrm{S}_{6}$. This material serves as an anisotropic magnet with coexisting Kondo physics and glassy spin dynamics at low temperatures. The DC magnetization identifies $T_{f}$ along the easy $c$-axis which shifts to a much lower temperature when $H \parallel ab$. Magnetization $M$--$H$ loop further corroborate the presence of magnetocrystalline anisotropy in the system \cite{del2002magnetothermal}. The ZFC/FC irreversibility in both directions, along with the frequency-dependent peak shift in the AC susceptibility, suggests the formation of spin glass ground state due to competing exchange interactions and magnetocrystalline anisotropy~\cite{del2002magnetothermal}. The frequency-dependent peak in $\chi'$ and valley in $\chi''$ signal the progressive slowing of spin fluctuations, and the Arrhenius analysis yields an activation energy $E_{\mathrm{a}} \approx 9.83$~kJ/mol that quantifies the energy barrier for this spin-freezing process.

The resistivity data reveal that the same localized moments responsible for the magnetic behavior also give rise to the Kondo scattering \cite{ray2025zero}.
The low-$T$ resistivity upturn and its field suppression confirm the presence of a Kondo resonance at the Fermi level. The Khosla-Fischer analysis captures the anisotropic nature of the high-order $s$-$d$ exchange interaction. The parameter $A_1$, which is proportional to the Kondo coefficient, shows a slope anomaly at $T_{f}$ for both $H \parallel ab$ and $H \parallel c$, although this slope disparity is more pronounced for $H \parallel c$ than for $H \parallel ab$~\cite{bao2026magnon}.
This indicates that the longitudinal spin fluctuations along the easy axis are directly frozen by the internal exchange field of the ferromagnetic interaction, thereby reducing the phase space for Kondo scattering \cite{brando2016metallic,shee2026interplay}. The contrasting temperature dependence of $A_2$ for $H \parallel ab$ and $H \parallel c$ evidences a distinct anisotropy in the spin-dependent scattering \cite{may2004negative}. The larger negative MR for $H \parallel ab$ indicates that an in-plane magnetic field can more effectively suppress spin-disorder scattering, suggesting stronger anisotropic coupling between the magnetic moments and the charge carriers within the $ab$-plane \cite{eckstein1996anisotropic,yin2025magnetism, karna2019consequences}. Thus, the anisotropic signatures of $A_1$ and $A_2$ independently suggest that the magnetic order parameter is likely uniaxial.

The Hall effect data further indicate the intimate coupling between magnetism and charge transport. The small yet finite AHE emerges exactly when the magnetic spin glass sets in. Crucially, the scaling of $\sigma_{xy}^{A}$ with $\sigma_{xx}$ places the present system on the side-jump branch of the universal AHE plot, indicating that the anomalous Hall conductivity is governed by the extrinsic side-jump mechanism rather than the intrinsic Berry-curvature contribution \cite{berger1970side}.
The fact that its $\sigma_{xy}^{A}$ value is the lowest among the reference materials at the boundary of the side-jump regime reflects the extremely weak spin-orbit scattering from the inherent magnetic moments.

In summary, the present system displays a rare combination of novel phenomena: anisotropic ferromagnetism, Kondo scattering, glassy spin freezing, and a side-jump-dominated anomalous Hall effect with an exceptionally small magnitude. The magnetic anisotropy dictates not only the static hysteresis but also the direction-dependent quenching of spin-flip transport channels and the character of the low-temperature dynamic state. These results highlight how correlated electron physics can be tuned by magnetic anisotropy in a Kondo-lattice framework, offering a model platform to study the interplay between local-moment order, itinerant spin scattering, and extrinsic Hall transport contributions.

\begin{center}
{\bf ACKNOWLEDGEMENTS}
\end{center}
This work was supported by the National Natural Science Foundation of China (Grants 12274369, 12604087, 12304071, 12574020) and the China Postdoctoral Science Foundation (Grant No. 2025M773352). A portion of work was supported by Zhejiang Provincial Natural Science Foundation of China (Grant Nos. LZ25A040003 and LQN26A040014) and the Young Scientists of Taishan Scholarship (Grant No. tsqn202408168). Work in Taiwan was supported by the National Science and Technology Council (NSTC), Taiwan. H.-T.J. also acknowledges support from NCHC, CINC-NTU, AS-iMATE-115-14, and CQT-NTHU-MOE, Taiwan. R.S. acknowledges the financial support provided by the Ministry of Science and Technology in Taiwan under project numbers NSTC-114-2124-M-001-009 and NSTC-113-2112-M-001-045-MY3, and Academia Sinica for the budget of AS-iMATE-114-12.

\textit{Data availability}. The data that support the findings of this article are not publicly available. The data are available from the authors upon reasonable request.

%\bibliography{reference}

%\input{Dy2Sb5r.bbl}

%References
%\bibliographystyle{apsrev4-1}

\end{document}